\documentclass{article}
\usepackage{natbib}
\usepackage{amsmath}
\usepackage{amssymb}
\usepackage{float}
\usepackage{natbib}
\usepackage[utf8]{inputenc}
\usepackage{enumerate}
\usepackage{rotating}
\usepackage{graphicx,psfrag,epsf}
\usepackage{amsthm}

\usepackage[top=2.5cm, bottom=2cm, left=1.75cm, right=1.75cm]{geometry}
\usepackage{tikz}
\usetikzlibrary{shapes,arrows}
\usepackage[none]{hyphenat} 
\usepackage{hyperref}
\hypersetup{
    colorlinks=true,
    linkcolor=blue,
    filecolor=blue,      
    urlcolor=blue,
		citecolor=blue,
}
\usepackage{multirow}
\usepackage{arydshln}

\newtheorem{proposition}{Proposition}

\newtheorem{note}{Note}

\title{Stewart Index in raise regression: detecting and dealing with multicollinearity}
\author{Rom\'an Salmer\'on-G\'omez \\ %
    {\small Department of Quantitative Methods for Economics and Business} \\ %
    {\small University of Granada} \\ %
    Catalina B. Garc\'ia-Garc\'ia \\ %
    {\small Department of Quantitative Methods for Economics and Business} \\ %
    {\small University of Granada} \\ %
    Ainara Rodr\'iguez-S\'anchez \\ %
    {\small Department of Applied Economics and Economic History} \\ %
    {\small National University of Distance Education (UNED)} %
}

\begin{document}
    \sloppy 
  \maketitle
    \begin{abstract}
The problem of detecting the degree of approximate multicollinearity in a multiple linear regression model, and of mitigating it, has been widely addressed in the literature. However, verifying that the degree of multicollinearity has been sufficiently reduced is rarely examined, with most efforts focused on verifying the reduction in the Mean Squared Error. Analyzing this possibility requires extending the diagnostic tools used to detect multicollinearity to the technique applied to mitigate it. This paper extends the Stewart Index to raise regression, showing the usefulness of this tool for detecting both essential and non-essential approximate multicollinearity, as well as its ability to determine whether the initial problem has been sufficiently mitigated. The results suggest that, when worrying non-essential multicollinearity is detected, the most appropriate solution is to center the variables causing the problem, while techniques such as raise or ridge regression should be reserved for cases where the detected multicollinearity is essential.
    \end{abstract}


\section{Introduction}

The detection and treatment of worrying approximate linear relationships between at least two independent variables in a linear regression model have been widely addressed in the literature, as this problem (known as approximate multicollinearity) can affect the numerical and statistical analysis of econometric models: the variances of the estimated coefficients may be inflated, or the coefficient estimates may be unstable \citep[see, for example,][]{FarrarGlauber1967, Gujarati2010, GunstMason1977, Johnston1972, Marquardt1970, Silvey1969, StockWatson2012, WillanWatts1978}.

At the same time, as estimation techniques alternative to Ordinary Least Squares (OLS) typically yield biased estimators, much of the effort is focused on obtaining estimates with the lowest possible Mean Squared Error (MSE). Thus, in the case of ridge regression \citep{HoerlKennard1970a, HoerlKennard1970b}, the paper by \cite {KibriaBanik2016} compiles 28 different proposals for estimating the ridge factor, which are compared based on the criterion of minimizing the MSE. Some examples include the works by \cite{DempsterSchatzoffWermuth1977}, \cite{Gibbons1981}, \cite{Hoerletal1975}, \cite{Kibria2003}, \cite{LawlessWang1976}, \cite{McDonaldGalarneau1975} and \cite{MunizKibria2009}.

However, little attention has been paid to checking whether the degree of approximate multicollinearity has been sufficiently reduced after applying the selected estimation technique. Clearly, this requires tools for the estimation technique used that make it possible to measure the degree of approximate multicollinearity present. That is, either existing OLS detection tools must be adapted to these techniques, or new tools must be developed specifically for them.

In this paper, we adapt the Stewart Index \citep{Stewart1987} as a detection tool for raise regression \citep{Garciaetal2011}, the estimation technique used to address the problem. As will be shown, the Stewart Index is chosen because it is able to detect different types of approximate multicollinearity, while raise regression is chosen because of the ease with which inference can be performed in the transformed model.

The structure of the paper is as follows: The Stewart Index is presented in Section \ref{theindexpart} while Section \ref{raisepart} explains the procedure of raise regression, a methodology used to deal with multicollinearity in practice. Previously, in the Section \ref{preliminares} some concepts are introduced to help readers understand the paper. Section \ref{theindexinraisepart} presents the adaptation of the Stewart Index in raise regression. Section \ref{empiricalpart} illustrates the contribution of the paper applying the methodology developed to two empirical examples. Main conclusions are summarized in Section \ref{conclu}.


\section{Preliminaries}
	\label{preliminares}

Given the following multiple linear regression model for $n$ observations and $p$ parameters (i.e., $p-1$ predictors plus the intercept):
\begin{equation}
	\mathbf{y} = \mathbf{X} \boldsymbol{\beta} + \mathbf{u},
	\label{model}
\end{equation}
where $\mathbf{X}$ is the matrix of independent variables, whose first column (a vector of ones) corresponds to the intercept, and $\mathbf{u}$ is the vector of random disturbances, which is assumed to be spherical. It is commonly stated that \citep[see][for further details]{MarquardtSnee1975, SneeMarquardt1984} worrying essential approximate multicollinearity exists if there is an approximate linear relationship between at least two independent variables included in $\mathbf{X}$, excluding the intercept. If the linear relationship is between the intercept and at least one of the remaining independent variables in the model, the approximate multicollinearity is said to be  of the non-essential type \footnote{Hereafter, the term multicollinearity will be used to refer to approximate multicollinearity, in order to make the document easier to read.}.

\cite{Salmeronetal2018} and \cite{Salmeronetal2020} show that the Variance Inflation Factor (VIF), one of the most widely used tools for detecting the degree of existing multicollinearity, is unable to detect non-essential multicollinearity, its scope being limited to the essential type. This makes sense because the VIF associated with an independent variable is obtained from the coefficient of determination of the following auxiliary regression:

\begin{equation}
	\mathbf{X}_{i} = \mathbf{X}_{-i} \boldsymbol{\alpha} + \mathbf{v},
	\label{model_auxiliar}
\end{equation}

where $\mathbf{X}_{i}$ is the $i$-th column of $\mathbf{X}$ and $\mathbf{X}_{-i}$ is the result of removing the $i$-th column from  $\mathbf{X}$. In the case of the intercept ($i=1$), the coefficient of determination of model (\ref{model_auxiliar}) is not defined because, as the dependent variable is constant, its total sum of squares is zero. Consequently, there is a VIF associated with each of the independent variables in model (\ref{model}), excluding the intercept.

It is widely accepted \citep[see, for example, ][]{Marquardt1970} that VIF values above 10 indicate that the degree of existing (essential) multicollinearity is worrying. On the other hand, \cite{Salmeronetal2020} establish that if one of the independent variables in model (\ref{model}) has a Coefficient of Variation (CV) below 0.1002506, then that variable has very little variability and is responsible for a non-essential multicollinearity problem, the solution being to center that variable.


\section{Detecting multicollinearity: the Stewart Index}\label{theindexpart}

\cite{Stewart1987} defined the collinearity indices with the aim of detecting the existing multicollinearity in the econometric model (\ref{model}). The Stewart Index, named as $k_i^2$ for variable $i$ with $i=1,\dots,p$, follows the expression below \citep[see][for further details]{Rodriguez2021}:
\begin{equation}
	\label{stewart_index}
	k_i^{2}=\frac{\mathbf{X}_i^t\mathbf{X}_i}{\mathbf{X}_i^t\mathbf{X}_i-\mathbf{X}_i^t\mathbf{X}_{-i}\left(\mathbf{X}_{-i}^t\mathbf{X}_{-i}\right)^{-1}\mathbf{X}_{-i}^t\mathbf{X}_i},
\end{equation}

where the notation used in model (\ref{model_auxiliar}), has been adopted. It can be observed that if $\mathbf{X}_i^{t} \mathbf{X}_{-i} = \mathbf{0}$, where $\mathbf{0}$ is a vector of appropriate dimensions, then $k_{i}^{2}=1$. That is, if $\mathbf{X}_{i}$ is unrelated to the remaining independent variables in the model, the Stewart Index attains its minimum value. Furthermore, as $\mathbf{X}_{-i}\mathbf{X}_{-i}$ is a positive-definite matrix, when $\mathbf{X}_i^{t}\mathbf{X}_{-i}\neq0$, $k_{i}^{2} \geq 1$.

\begin{itemize}
	\item If $i=1$, then the equation (\ref{stewart_index}) can be expressed as:
	$$k_{1}^{2} = \frac{1}{1-\frac{1}{n}\cdot\breve{\mathbf{X}}_{-1}(\mathbf{X}^t_{-1}\mathbf{X}_{-1})^{-1}\breve{\mathbf{X}}^t_{-1}},$$
	being $\breve{\mathbf{X}}_{-1}$ a matrix that contains the sum of all the observations for each variable (excluding the intercept), thus its dimension is $1\times(p-1)$.
	
	It is clear that $k_{1}^{2} = 1$ when $\breve{\mathbf{X}}_{-i}$ is a vector of zeros, which implies that all the independent variables have zero mean, that is, they are orthogonal to the intercept. Otherwise, the relationship between the intercept and the remaining independent variables is being measured, that is, non-essential multicollinearity.
	
	\item If $i\neq1$, then the equation (\ref{stewart_index}) can be expressed as:
	\begin{equation}
		k_{i}^{2} = \frac{\mathbf{X}^t_i\mathbf{X}_i}{SSR_i}, \quad i=2,\dots,p,
		\label{stewart2}
	\end{equation}
	where $SSR_{i}$ is the Sum of Squared Residuals of the auxiliary regression (\ref{model_auxiliar}).
	In this case, \cite{Salmeronetal2020velilla} and \cite{Salmeronetal2020} show that the following relationship holds between the Stewart Index and the VIF:
	\begin{equation}
		\label{stewart_vif}
		k_{i}^{2} = \text{VIF}_i + n\cdot\frac{\overline{\mathbf{X}}^2_i}{\text{SSR}_i}, \quad i=2,\dots,p,
	\end{equation}
	where $\overline{\mathbf{X}}_{i}$ represents the mean of $\mathbf{X}_i$ and $VIF_{i}$ is the VIF associated with the $i$-th variable ($i=2,\dots,p$).

	\cite{Salmeronetal2025_rvif}'s paper presents a redefinition of the VIF based on a modification of the orthogonal reference model. The proposed measure, known as RVIF, corresponds to the following expression:
	$$\text{RVIF}_i = \frac{1}{\text{SSR}_i}, \quad i=1,\dots,p.$$
	Consequently, the expression (\ref{stewart_vif}) can be rewritten as follows:
	$$k_{i}^{2} = \text{VIF}_i + n \cdot \overline{\mathbf{X}}^2_i \cdot \text{RVIF}_i, \quad i=2,\dots,p.$$

	If $\overline{\mathbf{X}}_{i} = 0$, then $k_{i}^{2} = \text{VIF}_i$. That is, when the $i$-th variable ($i=2,\dots,p$) is orthogonal to the intercept, the Stewart Index associated with that variable coincides with its VIF.\end{itemize}

These results are relevant because Stewart himself identifies his Index with the VIF, justifying a different name on four grounds \citep[see][Section 4]{Stewart1987}. However, expression  (\ref{stewart_vif}) shows that this equality holds only if the variable for which it is computed has zero mean. Likewise, it follows from the preceding lines that the main difference between the Stewart Index and the VIF is that the former can capture non-essential multicollinearity, whereas the latter cannot. Hence, it makes sense to treat the Stewart Index independently of the VIF.

It is also worth noting that \cite{Salmeronetal2020mathematics} show that the Stewart Index coincides with the VIF in the case of non-centered multiple linear regression models, that is, in models such as those given in expression (\ref{model}) in which the matrix $\mathbf{X}$ does not contain an intercept.

Since there is no intercept in the original model, there is none in model (\ref{model_auxiliar}), either, so the following decomposition of the sums of squares must be used to compute its coefficient of determination, instead of the one traditionally used when an intercept is present:

$$\sum \limits_{i=1}^{n} \mathbf{X}_{i}^{2} = \sum \limits_{i=1}^{n} \widehat{\mathbf{X}}_{i}^{2} + \sum \limits_{i=1}^{n} \mathbf{b}_{i}^{2},$$

where $\mathbf{b}$ denotes the residuals of model (\ref{model_auxiliar}). Using this decomposition to compute the VIF from the coefficient of determination defined in this way means that the resulting VIF (known as the non-centered VIF) coincides with the Stewart Index given in expression (\ref{stewart_index}).

Finally, \cite{Rodriguez2021} compute thresholds for the Stewart Index to determine whether the degree of multicollinearity is moderately or highly worrying. These values are shown in Table \ref{table_umbrales} as a function of the number of independent variables in model (\ref{model}). Note that the thresholds decrease as the number of independent variables increases.

\begin{table}
	\centering
	\begin{tabular}{ccc}
			\hline
			$p$ & Moderate & High \\
			\hline
			3 & 94.2851 & 200.0737 \\
			4 & 65.4293 & 134.0091 \\
			5 & 56.0921 & 112.6318 \\
			6 & 51.3500 & 101.7751 \\
			7 & 47.7193 & 93.4627 \\
			8 & 44.9490 & 87.1200 \\
			9 & 42.7804 & 82.1551 \\
			10 & 41.0191 & 78.1226 \\
			11 & 39.4323 & 74.4898 \\
			12 & 37.8233 & 70.8060 \\
			13 & 36.5529 & 67.8973 \\
			14 & 35.6599 & 65.8529 \\
			15 & 34.8511 & 64.0013 \\
			\hline
	\end{tabular}
		\caption{Thresholds for the Stewart Index as a function of the number of independent variables in the multiple linear regression model}
	\label{table_umbrales}
\end{table}

Using the values in this Table, the regression model $\textbf{Threshold} = \gamma_{1} + \gamma_{2} \mathbf{p} + \boldsymbol{\varepsilon}$, can be estimated, so that the Stewart Index threshold that determines whether the existing multicollinearity is moderate or high can be obtained as a function of the number of independent variables in the linear regression model analyzed. It is obtained that:

$$\mathbf{Moderate} = 80.184 - 3.542 \cdot \mathbf{p}, \ R^{2} = 0.705, \quad
\mathbf{High} = 167.789 - 8.11 \cdot \mathbf{p}, \ R^{2} = 0.705.$$

In all the individual and joint significance tests, p-values below 0.05 are obtained, so all the coefficients are significantly different from zero and both models are jointly valid.


\section{Dealing with multicollinearity: raise regression}\label{raisepart}

Once the presence of high multicollinearity has been detected, various methodologies that make it possible to mitigate the problem can be applied. These techniques include ridge regression \citep{HoerlKennard1970a, HoerlKennard1970b}, LASSO \citep{Tibshirani1996}, elastic-net \citep{ZouHastie2005} or raise regression \citep{Garciaetal2011}.

Raise regression has recently been developed in depth by \cite{Salmeronetal2020mathematicsBIS}, \cite{DelHierro2021} and \cite{Salmeronetal2025_ISR}, where expressions are obtained (among others) for the estimators of the coefficients of the independent variables, individual and joint inference, the MSE, the VIF and the Condition Number (CN).  \cite{Garciaetal2019b} show its relationship with residualization, and \cite{Garciaetal2020_ISR} its relationship with ridge regression.

Starting from model (\ref{model}), the raise regression consists of estimating the following model by OLS:
\begin{equation}
	\mathbf{y} = \widetilde{\mathbf{X}} \boldsymbol{\beta} + \mathbf{w},
	\label{model_raise}
\end{equation}
where $\widetilde{\mathbf{X}}$ denotes the matrix $\mathbf{X}$ after replacing $\mathbf{X}_{i}$ with $\widetilde{\mathbf{X}}_{i} = \mathbf{X}_{i} + \lambda \mathbf{e}_{i}$, where $\mathbf{e}$ is the vector of residuals obtained from the regression (\ref{model_auxiliar}). In this case, the $i$-th variable is said to have been raised and $\lambda$ is called the raising factor.

The choice of the variable to be raised, as well as the value of the raising factor, is discussed in the previously cited references. These studies also show that the coefficient of determination, the overall significance of the model, and the estimate of the disturbance variance are identical for models (\ref{model}) and (\ref{model_raise}), since the dependent variable is unchanged and the residuals are the same in both cases. Likewise, the individual inference associated with the raised variable remains unaffected.

In addition to the above advantages, this technique can mitigate the degree of multicollinearity present in model (\ref{model}). Specifically, $\mathbf{X}_{i}$ is replaced by a modified version, $\mathbf{X}_{i} + \lambda \mathbf{e}_{i}$, which is less closely related to the remaining explanatory variables in the model, $\mathbf{X}_{-i}$. This follows from the fact that, when model (\ref{model_auxiliar}) is estimated by OLS, it holds that $\mathbf{e}_{i}^{t} \mathbf{X}_{-i} = \mathbf{0}$.


\section{The Stewart Index in raise regression}\label{theindexinraisepart}

Once any technique aimed at mitigating the degree of multicollinearity in a multiple linear regression model has been applied, it is necessary to assess whether the degree of multicollinearity has been sufficiently reduced. To this end, this section develops the computation of the Stewart Index within the framework of the raise regression model, allowing this measure to be obtained after the multicollinearity-mitigation procedure has been applied. This extension complements the adaptations of the VIF, CN, and CV previously proposed in \cite{Salmeronetal2020mathematicsBIS}, \cite{DelHierro2021} and \cite{Salmeronetal2025_ISR}, respectively.

The derivations presented below distinguish between the case in which the Stewart Index is computed for the raised variable and the case in which it is computed for one of the remaining, non-raised variables. Essentially, the proposed extension consists of applying expression (\ref{stewart_index}) to the design matrix $\widetilde{\mathbf{X}}$ of model (\ref{model_raise}).


\subsection{The Stewart Index for the raised variable}

From expression (\ref{stewart_index}), the Index for the raised variable, $\widetilde{\mathbf{X}}_i$, would be:
\begin{equation}\label{indexraised1}
	k_{i}^{2} (\lambda) =\frac{\widetilde{\mathbf{X}}_i^t\widetilde{\mathbf{X}}_i}{\widetilde{\mathbf{X}}_i^t\widetilde{\mathbf{X}}_i-\widetilde{\mathbf{X}}_i^t\mathbf{X}_{-i}\left(\mathbf{X}_{-i}^t\mathbf{X}_{-i}\right)^{-1}\mathbf{X}_{-i}^t\widetilde{\mathbf{X}}_i}, \quad i=2,\dots,p.
\end{equation}
Note that raising the intercept is not meaningful, for the same reason that no VIF is associated with the intercept. Consequently, the case $i=1$ is excluded from the previous expression.\\

Taking into account that $\mathbf{e}_{i}^{t} \mathbf{X}_{-i} = \mathbf{0}$, is follows that:
\begin{eqnarray}
		\widetilde{\mathbf{X}}_i^t\mathbf{X}_{-i} &=& (\mathbf{X}_i^t+\lambda\mathbf{e}_i^t)\cdot\mathbf{X}_{-i} = \mathbf{X}_i^t\mathbf{X}_{-i}, \nonumber \\
		SSR_{i} &=& \mathbf{e}_{i}^t\mathbf{e}_{i} = \mathbf{e}_{i}^{t} \left( \mathbf{X}_{i} - \mathbf{X}_{-i} \widehat{\boldsymbol{\alpha}} \right) = \mathbf{e}_{i}^t\mathbf{X}_i-\mathbf{e}_{i}^t\mathbf{X}_{-i}\widehat{\boldsymbol{\alpha}} = \mathbf{e}_{i}^t\mathbf{X}_i. \label{ssr}
\end{eqnarray}

Likewise, equation (\ref{ssr}) implies that:
$$\widetilde{\mathbf{X}}_i^t\widetilde{\mathbf{X}}_i = (\mathbf{X}_i^t+\lambda\mathbf{e}_i^t) \cdot (\mathbf{X}_i+\lambda\mathbf{e}_i) = \mathbf{X}_i^t\mathbf{X}_i+\lambda\mathbf{X}_i^t\mathbf{e}_i+\lambda\mathbf{e}_i^t\mathbf{X}_i+\lambda^2\mathbf{e}_i^t\mathbf{e}_i = \mathbf{X}_i^t\mathbf{X}_i+\text{SSR}_i\cdot(2\lambda+\lambda^2).$$

Thus, expression (\ref{indexraised1}) can be rewritten as:
$$k_{i}^{2} (\lambda) =\frac{\mathbf{X}_i^t\mathbf{X}_i + SSR_i (2\lambda + \lambda^2)}{\mathbf{X}_i^t\mathbf{X}_i + SSR_i (2\lambda + \lambda^2) - \mathbf{X}_i^t\mathbf{X}_{-i} \left(\mathbf{X}_{-i}^t\mathbf{X}_{-i}\right)^{-1} \mathbf{X}_{-i}^t\mathbf{X}_i }, \quad i=2,\dots,p.$$

Given that $SSR_{i} = \mathbf{X}_i^t\mathbf{X}_i - \mathbf{X}_i^t\mathbf{X}_{-i} \left(\mathbf{X}_{-i}^t\mathbf{X}_{-i}\right)^{-1} \mathbf{X}_{-i}^t\mathbf{X}_i$, the previous expression is equivalent to:
$$k_{i}^{2} (\lambda) =\frac{\mathbf{X}_i^t\mathbf{X}_i + SSR_i (2\lambda + \lambda^2)}{SSR_i(1+\lambda)^2}, \quad i=2,\dots,p.$$

Finally, taking into account that equation (\ref{stewart2}) implies that $\mathbf{X}_i^t\mathbf{X}_i = k_{i}^{2} \cdot SSR_{i}$, the Stewart Index for the raised variable is given by the following expression:
\begin{equation}
	\label{stewart_alzada}
	k_{i}^{2} (\lambda) = \frac{SSR_{i} (k_{i}^{2} + 2\lambda + \lambda^{2})}{SSR_i (1+\lambda)^2} = \frac{k_{i}^{2} + 2\lambda + \lambda^{2}}{(1+\lambda)^2}, \quad i=2,\dots,p.
\end{equation} \newline

The following properties can be derived from expression (\ref{stewart_alzada}):

\begin{proposition}
	The extension of the Stewart Index for the raised variable coincides with the OLS Stewart Index when $\lambda=0$.
\end{proposition}

\begin{proof}
	Immediate. If $\lambda=0$, then $\text{k}_{i}^{2}(0) = k_{i}^{2}$ for $i=2,\dots,p$. 
\end{proof}

\begin{proposition}
	$\lim \limits_{\lambda \rightarrow +\infty} k_{i}^{2} (\lambda) = 1$ for $i=2,\dots,p$.
\end{proposition}

\begin{proof}
	Immediate. 
\end{proof}

\begin{proposition}
	$k_{i}^{2} (\lambda) \geq 1$ for $i=2,\dots,p$.
\end{proposition}

\begin{proof}
	Starting from $k_{i}^{2}(\lambda)<1$:
	$$k_{i}^{2}(\lambda) < 1 \Longleftrightarrow k_{i}^{2} + 2\lambda + \lambda^{2} < (1+\lambda)^2 = 1 + 2\lambda + \lambda^{2} \Longleftrightarrow k_{i}^{2} < 1.$$
	Since $k_{i}^{2} < 1$ is not possible, it follows that $k_{i}^{2} (\lambda) \geq 1$ for $i=2,\dots,p$.
\end{proof}

\begin{proposition}
	$k_{i}^{2} (\lambda)$ is decreasing in $\lambda$ for $i=2,\dots,p$.
\end{proposition}

\begin{proof}
	To demonstrate this fact, let's prove that the derivative of $k_{i}^{2} (\lambda)$ is negative:
	$$\frac{\partial k_{i}^{2} (\lambda)}{\partial \lambda} = \frac{(2+2\lambda)(1+\lambda)^{2} - 2(k_{i}^{2} + 2\lambda + \lambda^{2})(1+\lambda)}{(1+\lambda)^{4}} = \frac{2 (1-k_{i}^{2})}{(1+\lambda)^{3}}.$$
	Since $k_{i}^{2} \geq 1$ and $\lambda \geq 0$, it follows that $\frac{\partial k_{i}^{2} (\lambda)}{\partial \lambda} < 0$. Consequently, $k_{i}^{2} (\lambda)$ decreases as $\lambda$ increases, for $i=2,\dots,p$.
\end{proof}

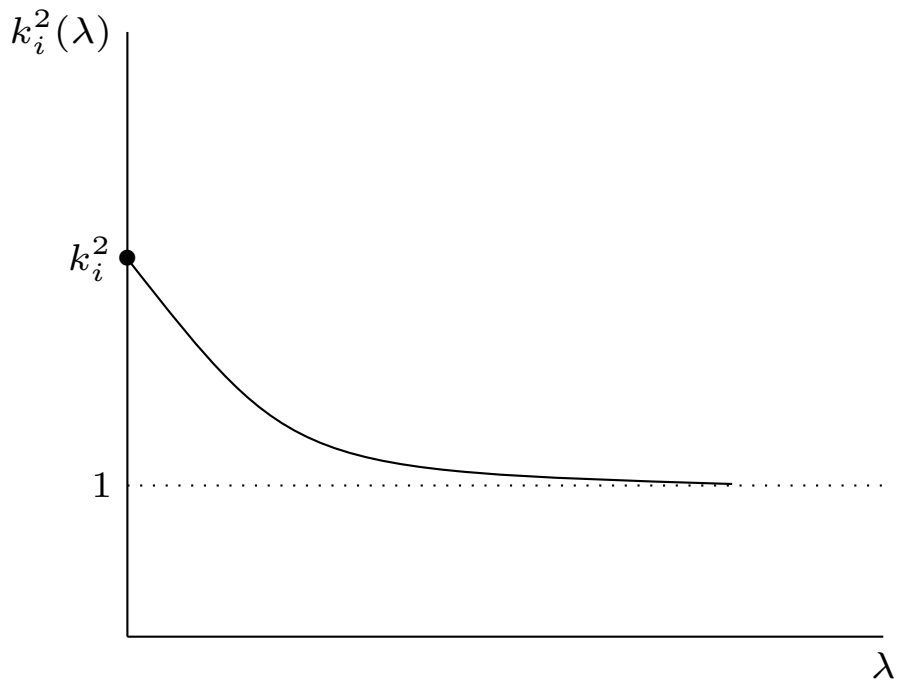
\begin{figure}
		\begin{center}
        \begin{minipage}[t]{6cm}
        {\scriptsize
        \begin{tikzpicture}
        \draw[] (0,0) -- (5,0) node[anchor=north] {$\lambda$};
        \draw[] (0,0) -- (0,4) node[left] {$k_{i}^{2}(\lambda)$};
        \draw (0,2.5) .. controls (1.1,1.1) .. (4,1.01);
        \draw[fill=black]
                    (0,2.5) node[left] {$k_{i}^{2}$}
                    (0,1) node[left] {1};
        \draw[dotted] (0,1) -- (5,1);
        \draw (0,2.5) node {$\bullet$};
        \end{tikzpicture}}
        \end{minipage}
        \caption{Continuity, monotony and asymptotic behavior of $k_{i}^{2} (\lambda)$ with the parameter $\lambda$}\label{fig1}
    \end{center}
\end{figure}

As a consequence of these four properties, the Stewart Index associated with the raised variable exhibits the behavior shown in Figure \ref{fig1}.

%
%
\subsection{The Stewart Index for the non raised variables}

From expression (\ref{stewart_index}), the Stewart Index for the non raised independent variables of the model would be:

\begin{equation}
	\label{indexraised4}
	k_{j}^{2} (\lambda) = \frac{\mathbf{X}_j^t\mathbf{X}_j}{\mathbf{X}_j^t\mathbf{X}_j-\mathbf{X}_j^t\widetilde{\mathbf{X}}_{-j}\left(\widetilde{\mathbf{X}}_{-j}^t\widetilde{\mathbf{X}}_{-j}\right)^{-1}\widetilde{\mathbf{X}}_{-j}^t\mathbf{X}_j}, \quad j=1,\dots,p, \ j\neq i,
\end{equation}
where matrix $\widetilde{\mathbf{X}}_{-j} = \begin{bmatrix} \mathbf{X}_{-i,-j} & \widetilde{\mathbf{X}}_{i}\end{bmatrix}$, and $\mathbf{X}_{-i,-j}$ denotes the matrix obtained by deleting the $i$-th and $j$-th columns from $\mathbf{X}$. It should be noted that the above expression does include the case $j=1$, in which the degree of non-essential multicollinearity is being quantified.

As shown in Appendix \ref{apendice}, for $j=1,\dots,p$ with $j\neq i$, expression (\ref{indexraised4}) is equivalent to:
\begin{equation}\label{indexraised6}
	k_{j}^{2}(\lambda) = \frac{\mathbf{X}_j^t\mathbf{X}_j}{\mathbf{X}_j^t\mathbf{X}_j - \mathbf{X}_{j}^t\mathbf{X}_{-i, -j}(\mathbf{X}_{-i, -j}^t\ \mathbf{X}_{-i, -j})^{-1}\mathbf{X}_{-i, -j}^t\ \mathbf{X}_j - \frac{\mathbf{X}_j^t\ \mathbf{e}_{ij}\ \mathbf{e}_{ij}^t\ \mathbf{X}_j}{SSR_{ij} + SSR_i \cdot(2\lambda+\lambda^2)}}.
\end{equation}

The following properties can be derived from expression (\ref{indexraised6}):

\begin{proposition}
The extension of the Stewart Index for non-raised variables coincides with the OLS Stewart Index for these variables when $\lambda = 0$.
\end{proposition}

\begin{proof}
		If $\lambda=0$, then $\widetilde{\mathbf{X}}_i=\mathbf{X}_i$, that is, $\widetilde{\mathbf{X}}_{-j}=\mathbf{X}_{-j}$.
		It immediately follows that expression (\ref{indexraised4}) is equivalent to:
		$$k_{j}^{2}(0)=\frac{\mathbf{X}_j^t\mathbf{X}_j}{\mathbf{X}_j^t\mathbf{X}_j-\mathbf{X}_j^t\mathbf{X}_{-j}\left(\mathbf{X}_{-j}^t\mathbf{X}_{-j}\right)^{-1}\mathbf{X}_{-j}^t\mathbf{X}_j} = k_{j}^{2}, \quad j=1,\dots,p, \ j\neq i.$$
\end{proof}

\begin{proposition}
	$\lim \limits_{\lambda \rightarrow +\infty} k_{j}^{2} (\lambda) = \frac{\mathbf{X}_j^t\mathbf{X}_j}{\mathbf{X}_j^t\mathbf{X}_j - \mathbf{X}_{j}^t\mathbf{X}_{-i, -j}(\mathbf{X}_{-i, -j}^t\ \mathbf{X}_{-i, -j})^{-1}\mathbf{X}_{-i, -j}^t\ \mathbf{X}_j}$ for $j=1,\dots,p$ with $j\neq i$.
\end{proposition}

\begin{proof}
	 Inmediate. 
\end{proof}

\begin{proposition}
	$k_{j}^{2} (\lambda) \geq 1$ for $j=1,\dots,p$ with $j\neq i$.
\end{proposition}

\begin{proof}
	It follows that $\lim \limits_{\lambda \rightarrow +\infty} k_{j}^{2} (\lambda) = k_{j,-i}^{2}$ where $k_{j,-i}^{2}$ denotes the Stewart Index corresponding to the linear regression model $\mathbf{y} = \mathbf{X}_{-i} \boldsymbol{\xi} + \boldsymbol{\nu}$ and the minimum possible value of the Stewart index is 1.

	Consequently, $k_{j}^{2} (\lambda) > k_{j,-i}^{2} \geq 1$ for $j=1,\dots,p$ with $j\neq i$.
\end{proof}

\begin{proposition}
	$k_{j}^{2} (\lambda)$ is decreasing in $\lambda$ for $j=1,\dots,p$ with $j\neq i$.
\end{proposition}

\begin{proof}
		To demonstrate this fact, lets prove that the derivative of $k_{j}^{2} (\lambda)$, for $j=1,\dots,p$ with $j\neq i$, is negative:
		$$\frac{\partial k_{j}^{2}(\lambda)}{\partial \lambda} = \frac{- \mathbf{X}_j^t \mathbf{X}_j \left( \frac{\mathbf{X}_j^t \mathbf{e}_{ij} \mathbf{e}_{ij}^t \mathbf{X}_j \cdot 2 SSR_i (1+\lambda)}{(SSR_{ij} + SSR_i \cdot(2\lambda+\lambda^2))^{2}} \right)}{\big( \mathbf{X}_j^t\mathbf{X}_j - \mathbf{X}_{j}^t\mathbf{X}_{-i, -j}(\mathbf{X}_{-i, -j}^t\ \mathbf{X}_{-i, -j})^{-1}\mathbf{X}_{-i, -j}^t\ \mathbf{X}_j - \frac{\mathbf{X}_j^t\ \mathbf{e}_{ij}\ \mathbf{e}_{ij}^t\ \mathbf{X}_j}{SSR_{ij} + SSR_i \cdot(2\lambda+\lambda^2)} \big)^2}.$$

Since $\mathbf{X}_j^t \mathbf{X}_j >0$, $\mathbf{X}_j^t\ \mathbf{e}_{ij}\ \mathbf{e}_{ij}^t\ \mathbf{X}_j = (\mathbf{X}_j^t\ \mathbf{e}_{ij})^{2} > 0$ and $\lambda >0$, it follows that $\frac{\partial k_{j}^{2} (\lambda)}{\partial \lambda} < 0$, consequently, $k_{j}^{2} (\lambda)$ decreases as $\lambda$ increases, for $j=1,\dots,p$ with $j\neq i$.
\end{proof}

As a consequence of these four properties, the Stewart Index associated with the non-raised variables exhibits a behavior similar to that of the raised variable. The main difference is that its horizontal asymptote is not equal to 1, but rather to another Stewart Index (see Figure \ref{fig2}).

\begin{figure}
		\begin{center}
        \begin{minipage}[t]{6cm}
        {\scriptsize
        \begin{tikzpicture}
        \draw[] (0,0) -- (5,0) node[anchor=north] {$\lambda$};
        \draw[] (0,0) -- (0,4) node[left] {$k_{j}^{2}(\lambda)$};
        \draw (0,2.5) .. controls (1.1,1.1) .. (4,1.01);
        \draw[fill=black]
                    (0,2.5) node[left] {$k_{j}^{2}$}
                    (0,1) node[left] {$k_{j,-i}^{2}$}
                    (0,0.25) node[left] {1};
        \draw[dotted] (0,1) -- (5,1);
				\draw[dotted] (0,0.25) -- (5,0.25);
        \draw (0,2.5) node {$\bullet$};
        \end{tikzpicture}}
        \end{minipage}
        \caption{Continuity, monotony and asymptotic behavior of $k_{j}^{2} (\lambda)$, $j \not= i$, with the parameter $\lambda$}\label{fig2}
    \end{center}
\end{figure}

\subsection{Raised Variable and Raising Factor}

\cite{Salmeronetal2025_ISR} proposes several criteria for determining both the variable to be raised and the value to be assigned to the raising factor. In this study, the explanatory variable with the highest Stewart Index under OLS will be selected as the candidate to be raised. The value of the raising factor will be chosen so that, after applying the raise regression, all Stewart Indices fall below the thresholds considered problematic in Table \ref{table_umbrales}.

%
\section{Empirical application}\label{empiricalpart}

The above results are illustrated below through two examples selected according to the type of problematic multicollinearity they exhibit: essential multicollinearity in the first case and non-essential multicollinearity in the second.

The R code \citep{Rproject} required to reproduce the results is available in the GitHub repository \url{https://github.com/rnoremlas/Stewart-index-in-raise-regresion}. In addition, the \textit{multiColl} package was used to diagnose the multicollinearity problem. Among other diagnostic measures \citep[see][for further details]{Salmeronetal2021_multicoll,Salmeronetal2022_multicoll}, this package implements the computation of the Stewart Index.

\subsection{Example 1: essential multicollinearity}

The following analysis considers the Klein and Goldberger model \citep{KleinGoldberger1964}, in which domestic consumption $\mathbf{D}$, is explained by wage income, $\mathbf{WI}$, non-farm non-wage income, $\mathbf{NFI}$, and farm income, $\mathbf{FI}$. Specifically, the degree of multicollinearity present in the following model will be diagnosed and subsequently addressed using the raise regression technique:
$$\mathbf{D} = \beta_{1} + \beta_{2} \mathbf{WI} + \beta_{3} \mathbf{NFI} + \beta_{4} \mathbf{FI} + \mathbf{u}.$$

This model was also analyzed in \cite{Rodriguez2021}, where it was addressed using ridge regression. Those results will be compared with the ones obtained here.

Based on the information presented in Table \ref{deteccion_ejemplo1}, essential multicollinearity appears to be problematic, as at least one VIF exceeds the threshold value of 10. In contrast, non-essential multicollinearity does not appear to be a concern, since all CVs are greater than 0.1002506. These findings are supported by the Stewart Indices, the largest of which corresponds to the wage income variable.

\begin{table}
	\centering
	\begin{tabular}{cccccc}
			\hline
			Variable & VIF & CV & Stewart Index & \% essential & \% non-essential \\
			\hline
			Intercept      &            &           & 17.863 & 0\% & 100\% \\
			Wage income    &  12.296 & 0.266 & 185.964 & 6.612\% & 93.387\% \\
			Non farm income&   9.230 & 0.250 & 156.500 & 5.897\% & 94.102\% \\
			Farm income    &   2.976 & 0.286 &  39.168 & 7.599\% & 92.400\% \\
			\hline
	\end{tabular}
	\caption{Variance inflation factor, coeficient of variation and Stewart Index for Klein and Goldberger data}
	\label{deteccion_ejemplo1}
\end{table}

In addition, it should be noted that the \textit{ki} command in the \textit{multiColl} package not only computes the Stewart Index, but also reports the percentages of essential and non-essential multicollinearity associated with each explanatory variable, calculated from expression (\ref{stewart_vif}). The rationale is as follows:
\begin{itemize}
	\item From (\ref{stewart_vif}), it follows that $k_{i}^{2} = essential + non-essential$, where the essential component is identified with the VIF, since, as discussed above, this measure is only capable of detecting essential multicollinearity.
	\item Dividing the \textit{essential} component by $k_{i}^{2}$ yields the percentage of essential multicollinearity associated with the variable under study. Similarly, dividing the \textit{non-essential} component by $k_{i}^{2}$ yields the percentage of non-essential multicollinearity.
	\item For the wage income variable, the corresponding percentages are $12.296544/185.96422 = 0.06612317$ and $(185.96422-12.296544)/185.96422 = 0.9338768$.
\end{itemize}
See \cite{Salmeronetal2020} for further details.

\begin{note}

It should be noted that high or low values of these percentages should not be interpreted as evidence that the corresponding type of multicollinearity is necessarily problematic. Rather, these percentages identify the contribution of each source of multicollinearity to the value of the Stewart Index.

For example, if all explanatory variables in this model are centered, the resulting Stewart Indices are, respectively, 1, 12.296, 9.230, and 2.976, with the percentage of essential multicollinearity equal to 100\% in all cases.
	
The fact that the Stewart Index associated with the intercept is equal to 1 indicates that the intercept is orthogonal to the remaining explanatory variables. Consequently, the Stewart Index of the remaining explanatory variables (whose means are equal to zero) coincides with their corresponding VIF values. Therefore, the 100\% indicates that all existing multicollinearity is of the essential type, not that it is necessarily problematic. To determine whether multicollinearity is a concern, the established diagnostic thresholds must be considered.

\end{note}

Having established that the degree of essential multicollinearity in the model is problematic, whereas non-essential multicollinearity is not, the raise regression procedure is applied. The first step is to select the variable to be raised. The wage income variable is chosen because it exhibits the highest Stewart Index.

Therefore, the selected variable is raised according to $\widetilde{\mathbf{WI}} = \mathbf{WI} + \lambda \mathbf{e}$ where $\mathbf{e}$ denotes the residual vector obtained from the following auxiliary regression:

$$\mathbf{WI} = \alpha_{1} + \alpha_{2} \mathbf{NFI} + \alpha_{3} \mathbf{FI} + \mathbf{v}.$$

The second step consists of determining the value of the raising factor, $\lambda$. To this end, the first value of $\lambda$ for which all Stewart Indices fall below the thresholds reported in Table \ref{table_umbrales} is selected. For this purpose, the Stewart Index is computed using expressions (\ref{stewart_alzada}) and (\ref{indexraised6}) for different values of  $\lambda$ (see Table \ref{table_stewart_landa1}. The value of $\lambda$ at which all Stewart Indices fall below 65.4293 (moderate multicollinearity) and 134.0091 (high multicollinearity) is then identified. The corresponding values are $\lambda = 1.1$ and $\lambda = 0.2$, respectively.

\begin{table}
	\centering
	\begin{tabular}{ccccc}
		\hline
		$\lambda$ & $k_{1}^{2}$ & $k_{2}^{2}$ & $k_{3}^{2}$ & $k_{4}^{2}$ \\ 
		\hline
		0.00 & 17.86 & 185.96 & 156.50 & 39.17 \\ 
		0.05 & 17.84 & 168.77 & 145.40 & 38.21 \\ 
		0.10 & 17.82 & 153.86 & 135.78 & 37.37 \\ 
		0.15 & 17.80 & 140.86 & 127.39 & 36.64 \\ 
		0.20 & 17.78 & 129.45 & 120.03 & 36.01 \\ 
		0.25 & 17.77 & 119.38 & 113.53 & 35.44 \\ 
		0.30 & 17.76 & 110.45 & 107.76 & 34.94 \\ 
		0.35 & 17.74 & 102.49 & 102.63 & 34.50 \\ 
		0.40 & 17.73 & 95.37 & 98.03 & 34.10 \\ 
		0.45 & 17.73 & 88.97 & 93.91 & 33.74 \\ 
		0.50 & 17.72 & 83.21 & 90.18 & 33.42 \\ 
		0.55 & 17.71 & 77.99 & 86.82 & 33.12 \\ 
		0.60 & 17.70 & 73.25 & 83.76 & 32.86 \\ 
		0.65 & 17.70 & 68.94 & 80.98 & 32.62 \\ 
		0.70 & 17.69 & 65.00 & 78.43 & 32.40 \\ 
		0.75 & 17.69 & 61.40 & 76.11 & 32.20 \\ 
		0.80 & 17.68 & 58.09 & 73.97 & 32.01 \\ 
		0.85 & 17.68 & 55.04 & 72.01 & 31.84 \\ 
		0.90 & 17.67 & 52.24 & 70.20 & 31.68 \\ 
		0.95 & 17.67 & 49.64 & 68.52 & 31.54 \\ 
		1.00 & 17.67 & 47.24 & 66.97 & 31.40 \\ 
		1.05 & 17.66 & 45.01 & 65.54 & 31.28 \\ 
		1.10 & 17.66 & 42.94 & 64.20 & 31.16 \\ 
   \hline
	\end{tabular}
	\caption{Stewart Index for raise regression in Klein and Goldberger data}
	\label{table_stewart_landa1}
\end{table}

For the selected values of $\lambda$ the raised model $\mathbf{D} = \beta_{1} + \beta_{2} \widetilde{\mathbf{WI}} + \beta_{3} \mathbf{NFI} + \beta_{4} \mathbf{FI} + \mathbf{w}$ is estimated by OLS. The resulting estimates, together with the conventional OLS estimates, are reported in Table \ref{tabla_estiamciones_ejemplo1}. The Table also reports the results obtained for the same model by \cite{Rodriguez2021} using ridge regression with a ridge factor\footnote{Note that the notation $\lambda$ is also adopted for the ridge factor, instead of the traditional notation $k$, in order to avoid possible confusion with the notation $k_{i}^{2}$ used for the Stewart Index.} equal to 17. In this case, the individual significance of the coefficients is assessed using bootstrap inference \citep[see, for example,][]{EfronTibshirani1986}.

\begin{table}
	\centering
	\begin{tabular}{ccccc}
			\hline
			Variable & OLS ($\lambda = 0$) & Raise ($\lambda = 0.2$) & Raise ($\lambda = 1.1$) & Ridge ($\lambda = 17$) \\
			\hline
			Intercept       & 18.702* (6.845) & 18.533* (6.830) &  18.172* (6.806) & 0.914* \\
			Wage income     & 0.380 (0.312) & 0.317 (0.260) & 0.181 (0.149) & 0.481 \\
			Non farm income & 1.419 (0.720) & 1.546* (0.631) & 1.820* (0.461) & 1.728* \\
			Farm income     & 0.533 (1.400) & 0.679 (1.342) & 0.992 (1.249) & 0.725 \\
			\hline
			$R^{2}(\lambda)$     & 0.919 & 0.919 & 0.919 & 0.262 \\
			$F_{3, 10}$ & 37.68 & 37.68 & 37.68 & \\
			$MSE(\lambda)$     & 49.434 & 48.984 & 48.811 & 317.516 \\
			\hline
			VIF & 12.296, 9.230, 2.976 & 8.844, 7.078, 2.736 & 3.561, 3.786, 2.368 &  \\
			CV & 0.266, 0.250, 0.286 & 0.270, 0.250, 0.286 & 0.301, 0.250, 0.286 &  \\
			\cline{2-5}
			\multirow{2}{*}{$k_{i}^{2}$} & 17.863, 185.964 & 17.782, 129.447 & 17.659, 42.942 & 1.739, 132.782 \\
			 & 156.500, 39.168 & 120.026, 36.005 & 64.198, 31.163 & 110.912, 20.342 \\
			\hline
	\end{tabular}
	\caption{OLS, raise and ridge estimation for Klein and Goldberger data (standard deviation in parentheses and signifficant coefficients marked with *)}
	\label{tabla_estiamciones_ejemplo1}
\end{table}

It can be observed that the application of alternative estimation techniques to OLS results in the coefficient associated with the non-farm income variable becoming significantly different from zero, whereas it was not statistically significant in the original OLS model. However, a comparison between the raise and ridge regressions reveals the following:

\begin{itemize}
	\item The raised models preserve both the coefficient of determination and the observed value of the overall significance test from the original OLS model. The coefficient of determination remains high, while the value of the F-statistic indicates that, at the 5\% significance level, the model is jointly significant, since it exceeds the corresponding critical value of 3.708.
	\item For the ridge model, the coefficient of determination is computed according to the procedure proposed by \cite{AinaraR22022}. It can be seen that this measure decreases substantially relative to the other models.	\item In all cases, both the VIF and the Stewart index decrease, falling below the thresholds considered problematic.
	\item It can also be observed that the CV of the raised variable increases, indicating greater variability and, consequently, a weaker relationship with the intercept.
	\item The estimate of the intercept differs substantially between the raised and ridge models. This is most likely due to the fact that ridge regression effectively yields a non-centered model, that is, a model without a genuine intercept term, since the first column of the design matrix is no longer identically equal to one after the ridge transformation is applied. Consequently, the use of ridge regression is not advisable when accurate estimation of the intercept is of particular interest.
	\item Raise regression improves the MSE obtained using OLS, while ridge regression yields a very high MSE. That is, although the goal was not to minimize the MSE for the chosen value of $\lambda$, the lowest MSE values are obtained in the raise regression, which is obviously desirable.
\end{itemize}

Taken together, these results support the use of raise regression rather than ridge regression. Among other advantages, raise regression provides a more coherent estimate of the intercept, while individual and joint statistical inference, as well as the assessment of goodness-of-fit, remain unchanged.

Furthermore, the extension of the Stewart Index to the raise regression framework makes it possible to select a value of the raising factor that sufficiently mitigates the existing multicollinearity, ensuring that all Stewart Indices fall below the established thresholds of concern.

\begin{figure}
	\centering
		\includegraphics[width=10cm]{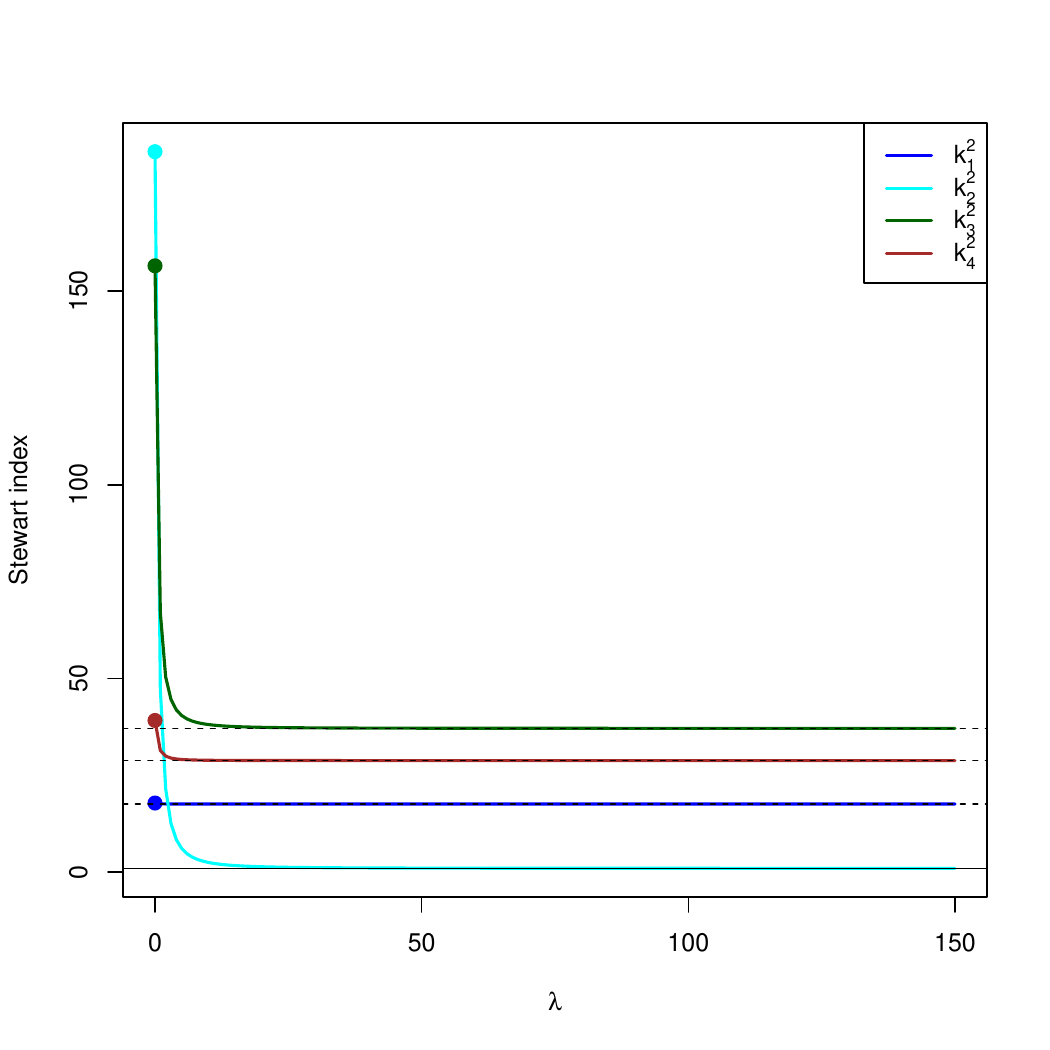}
	\caption{Stewart Index asymptotic behavior for Klein and Goldberger data}
	\label{fig_asintotica}
\end{figure}

Finally, Figure \ref{fig_asintotica} displays the Stewart Indices of all explanatory variables for $\lambda \in  \{0, 1, 2, \dots, 150\}$. 
The asymptotic behavior previously established for the non-raised variables can be clearly observed. In this case, their asymptotic values are 17.6, 37.130, and 28.815, which correspond to the Stewart Indices obtained from the model $\mathbf{D} = \xi_{1} + \xi_{2} \mathbf{NFI} + \xi_{3} \mathbf{FI} + \boldsymbol{\nu}$.
Likewise, the minimum value attained by the Stewart Index of the raised variable is 1.

\subsection{Example 2: non-essential multicollinearity}

This second example examines the model proposed by \cite{MooreMccabe1993} for Cheddar cheese produced in the La Trobe Valley, Victoria (Australia). Specifically, the dataset consists of 30 observations on cheese taste, $\mathbf{taste}$, acetic acid concentration, $\mathbf{acetic}$, hydrogen sulfide concentration, $\mathbf{h2s}$, and lactic acid concentration, $\mathbf{lastic}$. The model under consideration is:

$$\mathbf{taste} = \beta_{1} + \beta_{2} \mathbf{acetic} + \beta_{3} \mathbf{h2s} + \beta_{4} \mathbf{lastic} + \mathbf{u}.$$

Based on the information reported in Table \ref{deteccion_ejemplo2}, essential multicollinearity does not appear to be problematic, since all VIF values are very close to their minimum possible value of 1. In contrast, non-essential multicollinearity may be a concern, as the Stewart Indices associated with the intercept and the acetic variable are unusually large.

This suspicion is reinforced by the CV of acetic variable. Although its value exceeds the threshold of concern (0.1002506), it does so only marginally. It is also noteworthy that the percentage of non-essential multicollinearity is very high for all explanatory variables, particularly for acetic variable.

\begin{table}
	\centering
	\begin{tabular}{cccccc}
			\hline
			Variable & VIF & CV & Stewart index & \% essential & \% non-essential \\
			\hline
			Intercept &        &       & 113.850 & 0\%     & 100\% \\
			Acetic    &  1.831 & 0.102 & 177.574 & 1.031\%  & 98.968\% \\
			H2S       &  1.992 & 0.351 &  18.076 & 11.020\% & 88.979\% \\
			Lastic    &  1.937 & 0.206 &  47.196 & 4.106\%  & 95.893\% \\
			\hline
	\end{tabular}
	\caption{Variance Inflation Factor, Coeficient of Variation and Stewart Index for Moore and McCabe data}
	\label{deteccion_ejemplo2}
\end{table}

Having established that non-essential multicollinearity is problematic in this model, whereas essential multicollinearity is not, the raise regression procedure is applied. As in the previous example, the first step is to select the variable to be raised. The acetic variable is chosen because it exhibits the highest Stewart Index.

Therefore, this variable is raised according to $\widetilde{\mathbf{acetic}} = \mathbf{acetic} + \lambda \mathbf{e}$ where $\mathbf{e}$ is the vector of residuals obtained from the following auxiliary regression:

$$\mathbf{acetic} = \alpha_{1} + \alpha_{2} \mathbf{h2s} + \alpha_{3} \mathbf{lastic} + \mathbf{v}.$$

The second step consists of determining the value of the raising factor, $\lambda$. By selecting the first value of $\lambda$ for which all Stewart Indices fall below the thresholds reported in Table \ref{table_umbrales}, Table \ref{table_stewart_landa2} yields the values $\lambda = 0.66$ for the moderate multicollinearity threshold and $\lambda = 0.16$ for the high multicollinearity threshold.

\begin{table}
	\centering
	\begin{tabular}{ccccc}
		\hline
		$\lambda$ & $k_{1}^{2}$ & $k_{2}^{2}$ & $k_{3}^{2}$ & $k_{4}^{2}$ \\ 
		\hline
		0.00 & 113.85 & 177.57 & 18.08 & 47.20 \\ 
		0.02 & 110.38 & 170.72 & 17.98 & 46.98 \\ 
		0.04 & 107.11 & 164.25 & 17.88 & 46.78 \\ 
		0.06 & 104.02 & 158.15 & 17.80 & 46.59 \\ 
		0.08 & 101.10 & 152.38 & 17.71 & 46.41 \\ 
		0.10 & 98.34 & 146.93 & 17.63 & 46.24 \\ 
		0.12 & 95.73 & 141.76 & 17.56 & 46.08 \\ 
		0.14 & 93.25 & 136.87 & 17.49 & 45.93 \\ 
		0.16 & 90.90 & 132.22 & 17.42 & 45.78 \\ 
		0.18 & 88.67 & 127.81 & 17.36 & 45.64 \\ 
		0.20 & 86.54 & 123.62 & 17.30 & 45.51 \\ 
		0.22 & 84.53 & 119.63 & 17.24 & 45.39 \\ 
		0.24 & 82.60 & 115.84 & 17.19 & 45.27 \\ 
		0.26 & 80.77 & 112.22 & 17.13 & 45.16 \\ 
		0.28 & 79.03 & 108.77 & 17.08 & 45.05 \\ 
		0.30 & 77.36 & 105.48 & 17.04 & 44.95 \\ 
		0.32 & 75.77 & 102.34 & 16.99 & 44.85 \\ 
		0.34 & 74.25 & 99.34 & 16.95 & 44.76 \\ 
		0.36 & 72.80 & 96.47 & 16.91 & 44.67 \\ 
		0.38 & 71.41 & 93.72 & 16.87 & 44.58 \\ 
		0.40 & 70.08 & 91.09 & 16.83 & 44.50 \\ 
		0.42 & 68.80 & 88.57 & 16.79 & 44.42 \\ 
		0.44 & 67.58 & 86.15 & 16.76 & 44.34 \\ 
		0.46 & 66.41 & 83.84 & 16.73 & 44.27 \\ 
		0.48 & 65.28 & 81.61 & 16.69 & 44.20 \\ 
		0.50 & 64.20 & 79.48 & 16.66 & 44.14 \\ 
		0.52 & 63.16 & 77.43 & 16.63 & 44.07 \\ 
		0.54 & 62.17 & 75.45 & 16.60 & 44.01 \\ 
		0.56 & 61.21 & 73.56 & 16.58 & 43.95 \\ 
		0.58 & 60.28 & 71.73 & 16.55 & 43.89 \\ 
		0.60 & 59.39 & 69.97 & 16.53 & 43.84 \\ 
		0.62 & 58.54 & 68.28 & 16.50 & 43.79 \\ 
		0.64 & 57.71 & 66.65 & 16.48 & 43.74 \\ 
		0.66 & 56.91 & 65.08 & 16.45 & 43.69 \\ 
		0.68 & 56.15 & 63.56 & 16.43 & 43.64 \\ 
		0.70 & 55.41 & 62.10 & 16.41 & 43.59 \\  
   \hline
	\end{tabular}
	\caption{Stewart Index for raise regression in Moore and McCabe data}
	\label{table_stewart_landa2}
\end{table}

For the selected values of $\lambda$ the raised model $\mathbf{taste} = \beta_{1} + \beta_{2} \widetilde{\mathbf{acetic}} + \beta_{3} \mathbf{h2s} + \beta_{4} \mathbf{lastic} + \mathbf{w}$ is estimated by OLS. The resulting estimates, together with those obtained from the original model, are reported in Table \ref{tabla_estimaciones_ejemplo2}. The table also includes the results reported by \cite{Salmeronetal2020velilla} for the same model when the acetic variable is centered. It can be observed that:

\begin{itemize}
		\item In all cases, the global characteristics of the original model remain unchanged, namely the coefficient of determination and the observed value of the overall significance test.
		\item The model in which only the acetic variable is centered yields results similar to those obtained with the other approaches, even improving the individual significance of the intercept owing to the reduction in its estimated standard deviation.
		\item The model with the lowest MSE is the one that centers the acetic variable, followed by the raised model for $\lambda = 0.66$. In all cases, the original OLS MSE is improved.
\end{itemize}

These results suggest that, when problematic non-essential multicollinearity is detected, it may not be worthwhile to apply more complex techniques, such as raise regression, when compared with the much simpler strategy of centering the affected variable. In other words, the variable or variables responsible for the non-essential multicollinearity should first be centered. Subsequently, if problematic essential multicollinearity is still present, techniques such as raise regression may be applied to mitigate it.

\begin{table}
	\centering
	\begin{tabular}{ccccc}
			\hline
			Variable & OLS ($\lambda = 0$) & Raise ($\lambda = 0.16$) & Raise ($\lambda = 0.66$) & Centered ($\lambda = 0$) \\
			\hline
			Intercept       & -28.877 (19.735) & -28.700 (17.634) & -28.366 (13.954) & -27.075* (13.859) \\
			Acetic          & 0.328 (4.460) & 0.283 (3.845) & 0.197 (2.687) & 0.328 (4.460) \\
			H2S             & 3.912* (1.248) & 3.917* (1.226) & 3.926* (1.191) & 3.912* (1.248) \\
			Lastic          & 19.671* (8.629) & 19.700* (8.499) & 19.757* (8.302) & 19.671* (8.629) \\
			\hline
			$R^{2}(\lambda)$     & 0.652 & 0.652 & 0.652 & 0.652 \\
			$F_{3, 26}$ & 16.22 & 16.22 & 16.22 & 16.22 \\
			$MSE(\lambda)$     & 485.395 & 399.510 & 272.551 & 229.155 \\
			\hline
			VIF & 1.831, 1.992, 1.937 & 1.618, 1.920, 1.879 & 1.301, 1.813, 1.793 & 1.831, 1.992, 1.937 \\
			CV & 0.102, 0.351, 0.206 & 0.111, 0.351, 0.206 & 0.142, 0.351, 0.206 & 1.35$\cdot 10^{15}$, 0.351, 0.206 \\
			\cline{2-5}
			\multirow{2}{*}{$k_{i}^{2}$} & 113.850, 177.574 & 90.897, 132.223 & 56.914, 65.078 & 38.949, 1.831 \\
			 & 18.076, 47.196 & 17.422, 45.781 & 16.454, 43.686 & 18.076, 47.196 \\
			\hline
	\end{tabular}
	\caption{OLS, raise and centered estimation for KMoore and McCabe data (standard deviation in parentheses and signifficant coefficients marked with *)}
	\label{tabla_estimaciones_ejemplo2}
\end{table}

%
\section{Conclusions}\label{conclu}

This study demonstrates the usefulness of the Stewart Index for detecting both essential and non-essential multicollinearity, a feature that distinguishes it from the Variance Inflation Factor (VIF), contrary to what was originally suggested by Stewart in his seminal paper.

In addition, an extension of the Stewart Index to the raise regression framework is developed. Consequently, once this alternative estimation technique has been applied to a multiple linear regression model exhibiting problematic multicollinearity, it becomes possible to assess whether the linear relationships among the explanatory variables have been sufficiently mitigated.

The results obtained reveal properties similar to those previously derived for the extensions of the Variance Inflation Factor and the Condition Number to the raise regression framework.

Finally, it should be emphasized that, when non-essential multicollinearity is present, the most effective strategy for mitigating it is to center the variable or variables responsible for the problem. Alternative approaches, such as ridge regression or raise regression, are less efficient in dealing with this type of multicollinearity. In other words, techniques such as ridge regression and raise regression should primarily be employed when the problematic multicollinearity detected is of the essential type.


	
%
\bibliographystyle{apalike}
\bibliography{bibliografia}	
%
%
\appendix
\section{Derivation of the Stewart Index for non-raised variables}
	\label{apendice}
Taking into account that $\mathbf{e}_{i}^{t} \mathbf{X}_{-i} = \mathbf{0}$, the following equalities hold:
\begin{eqnarray}
	\widetilde{\mathbf{X}}_i^t\mathbf{X}_j &=& (\mathbf{X}_i^t+\lambda\mathbf{e}_i^t) \cdot \mathbf{X}_j = \mathbf{X}_i^t\mathbf{X}_j + \lambda\mathbf{e}_i^t\mathbf{X}_j = \mathbf{X}_i^t\mathbf{X}_j, \nonumber\\
	\widetilde{\mathbf{X}}_i^t\mathbf{X}_{-i, -j} &=& (\mathbf{X}_i^t+\lambda\mathbf{e}_i^t) \cdot \mathbf{X}_{-i, -j} = \mathbf{X}_i^t\mathbf{X}_{-i,-j} + \lambda\mathbf{e}_i^t\mathbf{X}_{-i,-j} = \mathbf{X}_i^t\mathbf{X}_{-i,-j}. \nonumber 
\end{eqnarray}

Recall also that $\widetilde{\mathbf{X}}_i^t\widetilde{\mathbf{X}}_i = \mathbf{X}_i^t\mathbf{X}_i + \text{SSR}_i\cdot(2\lambda+\lambda^2)$. Consequently:
\begin{eqnarray}
	\widetilde{\mathbf{X}}_{-j}^t\widetilde{\mathbf{X}}_{-j} &=& \left(
		\begin{array}{cc}
			\mathbf{X}_{-i, -j}^t\ \mathbf{X}_{-i, -j} & \mathbf{X}_{-i, -j}^t\ \widetilde{\mathbf{X}}_i\\
			\widetilde{\mathbf{X}}_i^t\mathbf{X}_{-i,-j} & \widetilde{\mathbf{X}}_i^t\widetilde{\mathbf{X}}_i
		\end{array} \right) = 
		\begin{pmatrix}
			\mathbf{X}_{-i, -j}^t\ \mathbf{X}_{-i, -j} & \mathbf{X}_{-i, -j}^t\ \mathbf{X}_i\\
			\mathbf{X}_i^t\mathbf{X}_{-i,-j} & \mathbf{X}_i^t\mathbf{X}_i + \text{SSR}_i\cdot(2\lambda+\lambda^2)
		\end{pmatrix}.\nonumber\\
	\widetilde{\mathbf{X}}_{-j}^t \mathbf{X}_{j} &=& \left(
			\begin{array}{c}
				\mathbf{X}_{-i, -j}^t\ \mathbf{X}_j\\
				\widetilde{\mathbf{X}}_i^t\ \mathbf{X}_j
			\end{array} \right) = 
			\begin{pmatrix}
				\mathbf{X}_{-i, -j}^t\ \mathbf{X}_j\\
				\mathbf{X}_i^t\ \mathbf{X}_j
			\end{pmatrix}.\nonumber
\end{eqnarray}

Denoting $\left( \widetilde{\mathbf{X}}_{-j}^t\widetilde{\mathbf{X}}_{-j} \right)^{-1} = \begin{pmatrix}
	\mathbf{A} & \mathbf{B} \\
	\mathbf{B}^t & c
\end{pmatrix}$, is verified that:

\begin{eqnarray}
	\mathbf{A} &=& (\mathbf{X}_{-i, -j}^t\ \mathbf{X}_{-i, -j})^{-1} + (\mathbf{X}_{-i, -j}^t\ \mathbf{X}_{-i, -j})^{-1} \cdot \mathbf{X}_{-i, -j}^t\ \mathbf{X}_i \cdot \text{c} \cdot \mathbf{X}_i^t\mathbf{X}_{-i,-j} \cdot (\mathbf{X}_{-i, -j}^t\ \mathbf{X}_{-i, -j})^{-1}, \nonumber\\
	\mathbf{B} &=& -(\mathbf{X}_{-i, -j}^t\ \mathbf{X}_{-i, -j})^{-1} \cdot \mathbf{X}_{-i, -j}^t\ \mathbf{X}_i \cdot \text{c}, \nonumber\\
	c &=& \big( \mathbf{X}_i^t\mathbf{X}_i + \text{SSR}_i \cdot(2\lambda+\lambda^2) - \mathbf{X}_i^t\mathbf{X}_{-i,-j} \cdot (\mathbf{X}_{-i, -j}^t\ \mathbf{X}_{-i, -j})^{-1} \cdot \mathbf{X}_i^t\mathbf{X}_{-i,-j} \big)^{-1}. \nonumber
\end{eqnarray}

These quantities can be expressed as follows:
\begin{eqnarray}
	c &=& \left( SSR_{ij} + SSR_i \cdot(2\lambda+\lambda^2) \right)^{-1},\nonumber\\
	\mathbf{B} &=& -\widehat{\boldsymbol{\delta}} \cdot c,\nonumber\\
	\mathbf{A} &=& (\mathbf{X}_{-i, -j}^t\ \mathbf{X}_{-i, -j})^{-1} + c \cdot \widehat{\boldsymbol{\delta}} \widehat{\boldsymbol{\delta}}^t,\nonumber
\end{eqnarray}
where $SSR_{ij}$ represents the squared sum of residuals of the auxiliary model $\mathbf{X}_i=\mathbf{X}_{-i,-j}\boldsymbol{\delta}+\boldsymbol{\epsilon}$, $\widehat{\boldsymbol{\delta}}$ is the OLS estimator of this model, $\widehat{\boldsymbol{\delta}}=(\mathbf{X}_{-i,-j}^t \mathbf{X}_{-i,-j})^{-1} \mathbf{X}_{-i,-j}^t \mathbf{X}_i$, and the corresponding estimated residuals are $\mathbf{e}_{ij}= \mathbf{X}_i-\mathbf{X}_{-i,-j}\widehat{\boldsymbol{\delta}}$. In this case, $\mathbf{e}_{ij}$ are orthogonal to the explanatory variables of the auxiliary regression, thus $\mathbf{e}_{ij}^t\mathbf{X}_{-i,-j}=\mathbf{0}$. Therefore:

\begin{eqnarray}
	\mathbf{X}_j^t\widetilde{\mathbf{X}}_{-j}\left(\widetilde{\mathbf{X}}_{-j}^t\widetilde{\mathbf{X}}_{-j}\right)^{-1}\widetilde{\mathbf{X}}_{-j}^t\mathbf{X}_j &=& \begin{pmatrix}
	\mathbf{X}_{j}^t\mathbf{X}_{-i, -j}\cdot\mathbf{A}+\mathbf{X}_{j}^t\mathbf{X}_i\cdot\mathbf{B}^t & &
	\mathbf{X}_{j}^t\mathbf{X}_{-i,-j}\cdot\mathbf{B}+ \mathbf{X}_{j}^t\mathbf{X}_i\cdot\text{c}
	\end{pmatrix} \cdot \begin{pmatrix}
	\mathbf{X}_{-i, -j}^t\ \mathbf{X}_j\\
	\mathbf{X}_i^t\ \mathbf{X}_j
	\end{pmatrix} \nonumber\\
	&=& [\mathbf{X}_{j}^t\mathbf{X}_{-i, -j}\cdot\mathbf{A}+\mathbf{X}_{j}^t\mathbf{X}_i\cdot\mathbf{B}^t]\cdot\mathbf{X}_{-i, -j}^t\ \mathbf{X}_j + [\mathbf{X}_{j}^t\mathbf{X}_{-i,-j}\cdot\mathbf{B}+ \mathbf{X}_{j}^t\mathbf{X}_i\cdot\text{c}]\cdot\mathbf{X}_i^t\ \mathbf{X}_j \nonumber\\
	&=& \big [ \mathbf{X}_{j}^t\mathbf{X}_{-i, -j}\cdot \big ( (\mathbf{X}_{-i, -j}^t\ \mathbf{X}_{-i, -j})^{-1} + \text{c} \cdot \widehat{\boldsymbol{\delta}}\widehat{\boldsymbol{\delta}}^t \big ) - \text{c} \cdot \mathbf{X}_j^t\mathbf{X}_i \cdot \widehat{\boldsymbol{\delta}}^t \big ] \cdot\mathbf{X}_{-i, -j}^t\ \mathbf{X}_j\nonumber\\
	&& - \text{c} \cdot \big [ \mathbf{X}_{j}^t\mathbf{X}_{-i,-j}\cdot \widehat{\boldsymbol{\delta}} - \mathbf{X}_{j}^t\mathbf{X}_i\big ] \cdot \mathbf{X}_i^t\ \mathbf{X}_j \nonumber\\
	&=& \mathbf{X}_{j}^t\mathbf{X}_{-i, -j}(\mathbf{X}_{-i, -j}^t\ \mathbf{X}_{-i, -j})^{-1}\mathbf{X}_{-i, -j}^t\ \mathbf{X}_j +  
	\text{c} \cdot \mathbf{X}_{j}^t\mathbf{X}_{-i, -j}\ \widehat{\boldsymbol{\delta}}\widehat{\boldsymbol{\delta}}^t\ \mathbf{X}_{-i, -j}^t\ \mathbf{X}_j \nonumber\\
	&& - \text{c} \cdot \mathbf{X}_j^t\mathbf{X}_i\ \widehat{\boldsymbol{\delta}}^t\ \mathbf{X}_{-i, -j}^t\ \mathbf{X}_j  
	- \text{c} \cdot \mathbf{X}_{j}^t\mathbf{X}_{-i, -j}\ \widehat{\boldsymbol{\delta}}\ \mathbf{X}_i^t\mathbf{X}_j 
	+ \text{c} \cdot \mathbf{X}_j^t\mathbf{X}_i\mathbf{X}_i^t\mathbf{X}_j \nonumber\\
	&=& \mathbf{X}_{j}^t\mathbf{X}_{-i, -j}(\mathbf{X}_{-i, -j}^t\ \mathbf{X}_{-i, -j})^{-1}\mathbf{X}_{-i, -j}^t\ \mathbf{X}_j\nonumber\\
	&& + \text{c} \cdot \mathbf{X}_{j}^t\big [ \mathbf{X}_{-i,-j}\ \widehat{\boldsymbol{\delta}}\widehat{\boldsymbol{\delta}}^t\ \mathbf{X}_{-i,-j}^t - \mathbf{X}_i\ \widehat{\boldsymbol{\delta}}^t\ \mathbf{X}_{-i,-j}^t - \mathbf{X}_{-i,-j}\ \widehat{\boldsymbol{\delta}}\ \mathbf{X}_i^t + \mathbf{X}_i\mathbf{X}_i^t\big ]\ \mathbf{X}_j\ \nonumber\\
	&=& \mathbf{X}_{j}^t\mathbf{X}_{-i, -j}(\mathbf{X}_{-i, -j}^t\ \mathbf{X}_{-i, -j})^{-1}\mathbf{X}_{-i, -j}^t\ \mathbf{X}_j\nonumber\\
	&& + \text{c} \cdot \mathbf{X}_{j}^t\big [ -(\mathbf{X}_i-\mathbf{X}_{-i,-j}\ \widehat{\boldsymbol{\delta}})\ \widehat{\boldsymbol{\delta}}^t\ \mathbf{X}_{-i,-j}^t + (-\mathbf{X}_{-i,-j}\ \widehat{\boldsymbol{\delta}}\ +\mathbf{X}_i)\ \mathbf{X}_i^t\big ]\ \mathbf{X}_j\  \nonumber\\
	&=& \mathbf{X}_{j}^t\mathbf{X}_{-i, -j}(\mathbf{X}_{-i, -j}^t\ \mathbf{X}_{-i, -j})^{-1}\mathbf{X}_{-i, -j}^t\ \mathbf{X}_j  \nonumber \\
	& & + \text{c} \cdot \mathbf{X}_{j}^t\big [ (\mathbf{X}_i-\mathbf{X}_{-i,-j}\ \widehat{\boldsymbol{\delta}}) (\mathbf{X}_i-\mathbf{X}_{-i,-j}\ \widehat{\boldsymbol{\delta}})^t \big ] \mathbf{X}_j\ \nonumber\\
	&=& \mathbf{X}_{j}^t\mathbf{X}_{-i, -j}(\mathbf{X}_{-i, -j}^t\ \mathbf{X}_{-i, -j})^{-1}\mathbf{X}_{-i, -j}^t\ \mathbf{X}_j 
	+ \text{c} \cdot \mathbf{X}_j^t\ \mathbf{e}_{ij}\ \mathbf{e}_{ij}^t\ \mathbf{X}_j.\nonumber
\end{eqnarray}	

So, the expression of the Stewart Index for the non raising independent variables is the following:
$$k_{j}^{2}(\lambda) = \frac{\mathbf{X}_j^t\mathbf{X}_j}{\mathbf{X}_j^t\mathbf{X}_j - \mathbf{X}_{j}^t\mathbf{X}_{-i, -j}(\mathbf{X}_{-i, -j}^t\ \mathbf{X}_{-i, -j})^{-1}\mathbf{X}_{-i, -j}^t\ \mathbf{X}_j - \frac{\mathbf{X}_j^t\ \mathbf{e}_{ij}\ \mathbf{e}_{ij}^t\ \mathbf{X}_j}{SSR_{ij} + SSR_i \cdot(2\lambda+\lambda^2)}}, \quad j=1,\dots,p, \ j\neq i.$$

\end{document}